\documentclass[a4paper,12pt]{report}
\usepackage[margin=1in]{geometry}
\usepackage{amsmath,amsfonts,bm}
\usepackage{graphicx,subcaption,xcolor}
\usepackage{setspace}
\usepackage[super,comma,sort&compress]{natbib}
\usepackage[hidelinks]{hyperref}
\usepackage{xurl}

\newcommand{\doi}[1]{\href{https://doi.org/#1}{doi:\nolinkurl{#1}}}

\begin{document}

\begin{center}
    {\large \textbf{Three design choices that can undermine \\ treatment-response GWAS}}

    \vspace{2em}

    Zachary R. McCaw,$^{1,\ddagger}$ Anthony P. Khawaja,$^{2}$ Dun Jack Fu,$^{2}$ Hugues Aschard,$^{3}$ \\
    Colm O'Dushlaine,$^{4}$ Thomas W. Soare,$^{5,*}$ George Davey Smith$^{6,*}$ \\

    \vspace{1em}
    \small

    $^{1}$Causal Labs, San Francisco, CA, USA \\

    $^{2}$NIHR Biomedical Research Centre, Moorfields Eye Hospital NHS Foundation Trust and UCL Institute of Ophthalmology, London, UK \\

    $^{3}$Department of Computational Biology, Institut Pasteur, Universit\'e Paris Cit\'e, Paris, France \\

    $^{4}$Eli Lilly and Company, Boston, MA, USA \\

    $^{5}$Alnylam Pharmaceuticals, Cambridge, MA, USA \\

    $^{6}$MRC Integrative Epidemiology Unit, University of Bristol, Bristol, UK \\[0.5em]

    $^{*}$These authors contributed equally to this work.

    $^{\ddagger}$Correspondence to: Zachary R. McCaw, \texttt{zmccaw@alumni.harvard.edu}

\end{center}

\newpage
\doublespacing
\setlength{\parindent}{1.25em}

\section*{\normalsize Abstract}

Genetic studies of treatment response aim to discover loci and inform treatment selection. A common approach models percentage change from baseline, adjusts for the baseline measurement, and analyzes treated participants alone. This design raises three distinct problems. First, a constant per-allele association with percentage change forces the association on the follow-up scale to be proportional to baseline. When that restriction is wrong, it can distort association estimates and complicate comparisons across cohorts. Second, adjusting for a heritable baseline can induce collider bias, creating, masking, or reversing genetic associations. Third, restricting analysis to treated participants can induce selection bias and makes it impossible to distinguish prognostic associations from those predictive of treatment response. These problems can lead to false discoveries, missed signals, and unsupported claims about who benefits from treatment. We illustrate the proportionality constraint using a published study of weight loss after glucagon-like peptide-1 receptor agonist therapy. By construction, the model implies a per-allele difference in follow-up body mass index 1.8 times as large at a baseline of 45 as at 25. We show how to derive standardized relative changes from a direct model of follow-up and compare treatment effects across genotypes.

\medskip
\noindent\textbf{Keywords}\enspace pharmacogenomics, percentage change, baseline adjustment, collider bias, selection bias, effect modification

\newpage
\section*{\normalsize Introduction}

A central goal of pharmacogenetics research is to determine whether the benefit of one treatment over another varies with genotype.\cite{smit2018} For some medications, genotype already informs drug choice and dosing.\cite{elrouby2025} For continuous endpoints, a common design models percentage change in treated participants and adjusts for the baseline measurement. The percentage-change model dictates how genetic associations scale with baseline. Baseline adjustment can induce associations through conditioning. A treated-only analysis generally cannot tell whether a genetic association with outcome reflects prognosis, predicts differential treatment response, or both. These choices can misdirect follow-up studies and lead to misinformed prescribing decisions.

Percentage change is a meaningful way to quantify response when the same absolute change has different clinical implications across heterogeneous baselines. Simultaneously using baseline as a denominator and as a covariate requires separate justification. Multiple recent high-profile studies have implemented this design. German et al. modeled percentage weight change after glucagon-like peptide-1 (GLP1) receptor agonist therapy and after bariatric surgery in separate analyses of selected variants and polygenic scores, adjusting for baseline weight.\cite{german2025} Haas et al. modeled maximum observed percentage weight loss in a genome-wide analysis of semaglutide response, adjusting for initial weight.\cite{haas2026} Trompet et al. modeled percentage reduction in low-density lipoprotein (LDL) cholesterol with adjustment for baseline LDL cholesterol in a candidate-variant analysis of pravastatin response.\cite{trompet2016}

As a running example, we consider a genome-wide association study (GWAS) by Su et al. of self-reported weight loss among 23andMe participants using semaglutide or tirzepatide. The primary GWAS modeled percentage change in body mass index (BMI) among 15,237 participants of European ancestry, adjusting for baseline BMI and other covariates. The estimated association per copy of the T allele at rs10305420, a missense variant in \textit{GLP1R}, was $-0.641$ percentage points of BMI change (95\% Wald CI $-0.840$ to $-0.441$, calculated from their reported standard error). The association replicated using electronic health records from 4,855 All of Us participants after mean imputation of missing weekly doses. Su et al. concluded that variation in the drug target gene \textit{GLP1R} contributes to differences in weight loss and could help predict outcomes after treatment initiation.\cite{su2026} We use this study to illustrate how each design choice shapes the interpretation of a genetic association with weight loss. Our critique pertains to the broader practice of modeling percentage change with baseline adjustment in treated cohorts, not the particular findings of an association between \textit{GLP1R} and weight loss.

\section*{\normalsize Constant relative contrasts force absolute contrasts to scale with baseline}

Genetic associations with ratio traits can reflect associations with the numerator, the denominator, or both.\cite{mccaw2025} For relative change, the denominator is the baseline. Let $Y_{1}>0$ and $Y_{2}$ be the baseline and follow-up measurements, $G$ the effect-allele count, and $\bm{X}$ the other covariates. With the $\beta$ terms denoting regression coefficients, an additive model for signed relative change, expressed as a fraction, is
\begin{equation}
\mathbb{E}\left(\frac{Y_{2}-Y_{1}}{Y_{1}}\mid G,Y_{1},\bm{X}\right)=\beta_{0}+\beta_{G}G+\beta_{1}Y_{1}+\bm{\beta}_{X}^{\top}\bm{X}.
\label{eqn:rel-change-model}
\end{equation}
Su et al. used a model of this form.\cite{su2026} Because $Y_{1}$ is in the conditioning set, it can be moved outside the expectation.\cite{kronmal1993,mooldijk2025} Multiplying both sides by $Y_{1}$ and adding $Y_{1}$ gives the implied mean on the follow-up scale,
\begin{equation*}
\mathbb{E}(Y_{2}\mid G,Y_{1},\bm{X})=(1+\beta_{0})Y_{1}+\beta_{G}Y_{1}G+\beta_{1}Y_{1}^{2}+Y_{1}\bm{\beta}_{X}^{\top}\bm{X}.
\end{equation*}

Several properties of the implied follow-up model are noteworthy. First, every term contains a factor of $Y_{1}$. The per-allele contrast is therefore $\beta_{G}Y_{1}$, and the contrasts for the other covariates likewise scale with baseline. As a result, this model cannot represent a scenario in which genotype or covariates shift the expected follow-up measurement by a constant amount across baseline values. Second, genotype and covariates enter only through interactions with $Y_{1}$, a departure from the usual regression hierarchy, which requires interactions to enter with their corresponding main effects. If the underlying follow-up associations have main effects, the model must approximate them through those interactions. Third, the coefficients for $G$ and $\bm{X}$ in equation~\eqref{eqn:rel-change-model} become coefficients of interactions with $Y_{1}$ on the follow-up scale. These coefficients will generally be biased as estimates for main effects on the follow-up outcome. 

Holding other covariates fixed, the estimate from Su et al. implies a per-allele contrast of $-0.160$ BMI units at a baseline BMI of 25 and $-0.288$ BMI units at a baseline BMI of 45.\cite{su2026} Their magnitudes differ by a factor of $45/25=1.8$ because the model requires the contrast to be proportional to baseline BMI. 

In two equally sized groups with baseline BMIs of 25 and 45 and the same genotype distribution, a constant reduction of $0.2$ BMI units per allele corresponds to $-0.800$ and $-0.444$ percentage points per allele, respectively. In a relative-change analysis with genotype and baseline BMI as covariates, the population least-squares coefficient for genotype is their average, $-0.622$ percentage points per allele. The implied absolute-scale contrasts from this model of $-0.156$ and $-0.280$ BMI units respectively understate the magnitude of the effect at BMI 25 and overstate it at BMI 45. Subgroups or cohorts with different baseline BMI distributions can therefore yield different fitted percentage-point coefficients even when they share the same relationship on the follow-up scale.

\section*{\normalsize Baseline adjustment can create or mask genetic signals}

Baseline adjustment can change which loci a GWAS discovers. Collider bias can arise when conditioning on a baseline influenced by both genotype and other determinants of follow-up.\cite{aschard2015,mccaw2025} In Figure~\ref{fig:selection-bias}, a variant $G$ and an unmeasured factor $U$ both increase baseline BMI. Here $U$ might represent metabolic disease severity or insulin resistance. Even if $G$ and $U$ are independent in the source population, among people with the same baseline BMI, a carrier of a BMI-increasing allele can tend to have less of $U$. Conditioning on baseline BMI can thus induce a negative association between $G$ and $U$. If $U$ also raises follow-up BMI independently of its effect on baseline BMI, carriers can then appear to have lower follow-up BMI, and more weight loss at that baseline, through the association introduced by adjustment. This can occur whether the outcome is expressed on the absolute or the relative change scale. 

The induced association can produce a signal in the absence of a direct genetic contribution to follow-up. Where a direct association exists, the induced component can amplify it, attenuate it, or reverse its apparent direction. The direction and magnitude of this distortion depend on the causal relationships among the variant, baseline, and follow-up. A larger sample size can improve estimation precision but does not remove the bias. 

There are legitimate reasons to study genotype contrasts at a fixed baseline. For example, the baseline can lie on a pathway from genotype to follow-up, and conditioning removes variation through that pathway while potentially opening the collider path. Studies of statin response have reached different recommendations about adjustment under different assumptions about how genotype, baseline, and follow-up are related.\cite{oniorisan2020,zhang2022,xie2026} We recommend reporting marginal genetic associations with baseline and follow-up, with uncertainty, and contrasting the follow-up estimates with and without baseline adjustment.\cite{mccaw2025} To facilitate the comparison, these analyses should use the same outcome scale and the same patient population. Close agreement between the estimates suggests distortion by collider bias is less likely. A discrepancy can suggest the presence of collider bias, an association mediated by the baseline, or other issues, such as residual confounding. Baseline measurement error can further affect the comparison, especially when the same noisy value is used to construct the change outcome and as a covariate.\cite{oniorisan2020,zhang2022}

Reporting the genetic association with pretreatment BMI helps interpret an association with follow-up BMI. If genotype groups differ at baseline, the follow-up association may partly reflect differences already present before treatment. A clear follow-up association alongside a precise estimate showing little or no baseline association suggests that BMI diverged by genotype during follow-up. Comparing baseline and follow-up BMI by genotype in treated patients and a suitable comparator group helps distinguish differences in prognosis from differences in treatment response.\cite{smit2018}

\section*{\normalsize Treated-only studies can bias associations and mislead prescribing}

\begin{figure}[tbp]
    \centering

    \begin{subfigure}{0.83\textwidth}
        \centering
        \caption{}
        \label{fig:selection-bias}
        \includegraphics[width=0.92\linewidth]{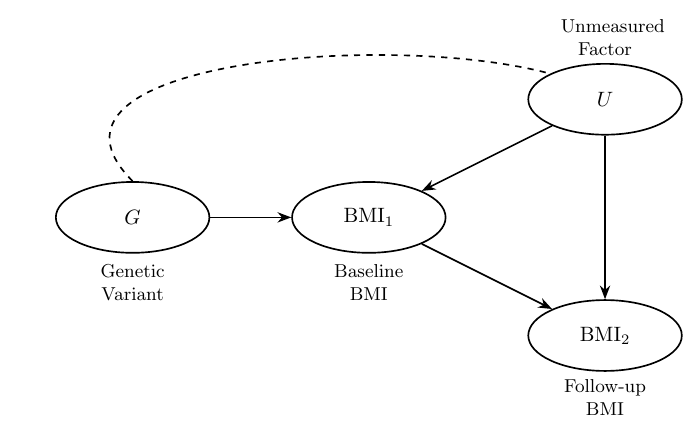}
    \end{subfigure}

    \medskip

    \begin{subfigure}{0.88\textwidth}
        \centering
        \caption{}
        \label{fig:index-bias}
        \includegraphics[width=\linewidth]{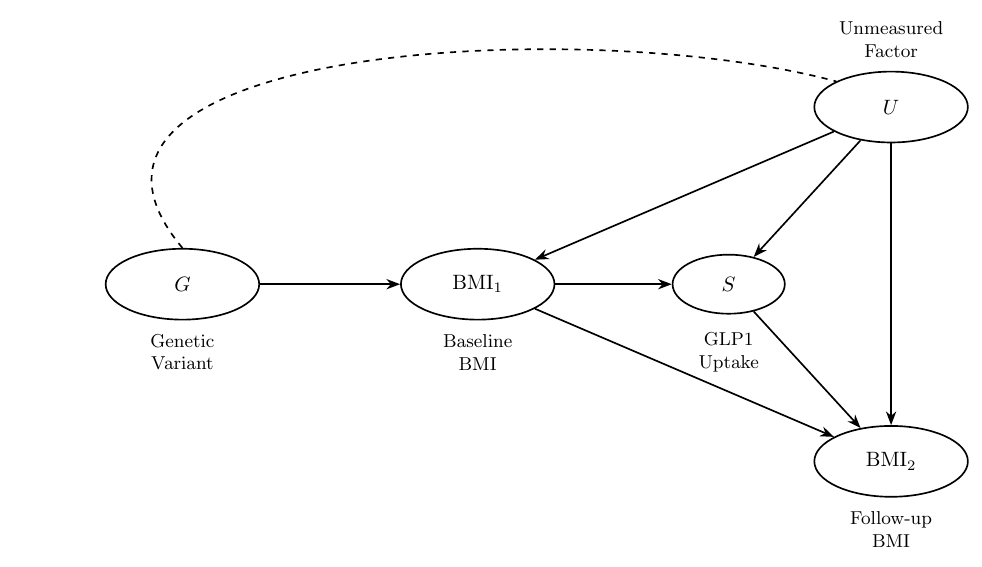}
    \end{subfigure}

    \caption{\textbf{Conditioning on baseline BMI and restricting analysis to GLP1 users can distort genetic associations with follow-up BMI.} Panel (a) illustrates the path opened by conditioning on baseline BMI. Panel (b) adds the path through treatment uptake, which can open when the analysis is restricted to users. Conditioning on baseline BMI blocks the displayed selection path through uptake and can open the path through the baseline collider. The dashed lines represent induced associations between genotype and the unmeasured factor.}
\end{figure}

In the observational setting, treatment initiation depends on which patients qualify for therapy and are able to obtain it. Restricting a GWAS to medication users can make genetic variants associated with those decisions appear to predict response.\cite{chong2026} An analogous problem arises in studies of disease progression, where restricting analysis to people who have developed the disease can induce associations among its causes. If one of those causes also influences progression, a variant that affects disease susceptibility alone can appear to predict prognosis, a phenomenon known as index-event bias.\cite{dahabreh2011,dudbridge2019,mitchell2023} In Figure~\ref{fig:index-bias}, GLP1 uptake ($S$) plays the role of the index event. Genotype can influence initiation through baseline BMI. If an unmeasured factor $U$, such as metabolic disease severity, influences both uptake and follow-up BMI, selecting on uptake opens a path between genotype and follow-up.
\begin{equation*}
G \rightarrow \text{BMI}_{1} \rightarrow \boxed{S} \leftarrow U \rightarrow \text{BMI}_{2}.
\end{equation*}
In Figure~\ref{fig:index-bias}, adjusting for baseline BMI blocks the selection path through $S$ but can open the collider path through baseline BMI.

The first selection step is the restriction to eligible patients who initiate therapy. If higher BMI and more severe metabolic disease both make treatment more likely, carriers of a BMI-increasing allele may have milder disease than noncarriers among initiators. This difference can induce a genetic association with weight loss if disease severity also affects follow-up BMI. A second step occurs when the analysis requires a recorded follow-up BMI among initiators. For example, suppose a variant increases nausea and patients with nausea are unlikely to return if they have lost little weight. Requiring a follow-up BMI can then preferentially include carriers who lost more weight, creating an apparent genetic association with weight loss. We recommend reporting who was eligible, who initiated treatment, and who contributed follow-up BMI.

Genetic data offer a complementary way to investigate selection at treatment initiation. Among treatment initiators, variants that influence uptake can become correlated even if they are independent in the eligible population. Comparing the observed correlations with those expected in the eligible population can therefore help detect selection into treatment.\cite{shapland2025}

A \textit{prognostic} variant is associated with the outcome irrespective of treatment. A \textit{predictive} variant modifies the effect of a treatment on the outcome. A variant can be both prognostic and predictive.\cite{best2016,smit2018} An association with response among treated patients alone cannot establish whether a variant is prognostic, predictive, or both, even when the association replicates. For example, the association of \textit{APOE} $\varepsilon 4$ with amyloid-related imaging abnormalities among aducanumab recipients does not by itself establish whether aducanumab increases risk more in carriers than in noncarriers.\cite{loomis2024} To assess whether the effect of treatment relative to no treatment varies by genotype, we recommend comparing genotype--outcome associations in treated and comparable untreated patients. Using a treated-only association to guide prescribing risks favoring a drug for patients who would fare as well with an alternative, or withholding it from patients who would benefit.

\section*{\normalsize Direct models of follow-up support standardized relative change}

We first specify the target population, follow-up time, and outcome scale. We then model follow-up directly and use the fitted values to estimate relative change without requiring the per-allele difference in follow-up to scale with baseline. For example, a study might aim to estimate the difference in expected six-month BMI per additional allele among treated participants with the same baseline BMI and covariates. A model fitted among these treated participants might take the form
\begin{equation*}
\mathbb{E}(Y_{2}\mid G,Y_{1},\bm{X})=\alpha_{0}+\alpha_{G}G+f(Y_{1})+\bm{\alpha}_{X}^{\top}\bm{X}.
\end{equation*}
Here, $\alpha_{0}$ is an intercept, $\alpha_{G}$ and $\bm{\alpha}_{X}$ are the main effects of genotype and covariates, respectively, and $f(Y_{1})$ is a flexible function of the baseline. Under this specification, $\alpha_{G}$ is the expected difference in absolute BMI change per additional allele, holding the baseline and covariate profile fixed. If the genetic association is expected to vary with baseline BMI, this can be evaluated directly by adding a genotype-by-baseline interaction,
\begin{equation*}
\mathbb{E}(Y_{2}\mid G,Y_{1},\bm{X})=\alpha_{0}+\alpha_{G}G+\alpha_{GY_{1}}G\widetilde{Y}_{1}+f(\widetilde{Y}_{1})+\bm{\alpha}_{X}^{\top}\bm{X}.
\end{equation*}
For interpretability, the model uses centered baseline BMI, $\widetilde{Y}_{1}=Y_{1}-Y_{0}$, where $Y_{0}$ is the reference value. The coefficient $\alpha_{G}$ is the expected difference in follow-up BMI per additional allele at the reference BMI, and $\alpha_{GY_{1}}$ is the change in that difference per unit increase in baseline BMI. The direct follow-up model retains the main effects and allows the interaction to be tested explicitly. Because these per-allele contrasts are conditional on baseline BMI, they remain susceptible to the collider bias described above. German et al. used an explicit interaction between baseline weight and each genetic exposure in a sensitivity analysis that modeled follow-up weight directly.\cite{german2025}

The follow-up model also allows for straightforward reporting of relative changes. We denote the fitted mean follow-up BMI among treated participants by $m_{1}(g,y_{1},\bm{x})$ for genotype $g$, baseline BMI $y_{1}$, and covariates $\bm{x}$. The predicted relative change for that profile is $[m_{1}(g,y_{1},\bm{x})-y_{1}]/y_{1}$. For each genotype, these predictions can be averaged over the same target population of $N$ treated participants, indexed by $i$, to compare genotypes at a common distribution of baseline and covariate values. The resulting mean is
\begin{equation*}
R_{1}(g)=\frac{1}{N}\sum_{i=1}^{N}\frac{m_{1}(g,Y_{1,i},\bm{X}_{i})-Y_{1,i}}{Y_{1,i}}.
\end{equation*}
Here, $R_{1}(g)$ is the standardized mean relative change for genotype $g$ in the treated population. Reporting the target population clarifies whose baseline and covariate distribution the mean represents, and using a common target distribution facilitates comparisons across cohorts.

\section*{\normalsize Treatment comparisons assess whether effects vary by genotype}

Assessing whether genotype modifies a treatment effect requires comparing the treatment of interest with a specified reference strategy. Let the binary indicator $A$ equal 1 for the treatment of interest and 0 for the reference strategy. We extend the direct follow-up model from the preceding section by fitting a single regression to both groups, with a treatment coefficient $\gamma_{A}$ and a genotype-by-treatment interaction coefficient $\gamma_{GA}$.
\begin{equation*}
\mathbb{E}(Y_{2}\mid G,A,Y_{1},\bm{X})=\gamma_{0}+\gamma_{G}G+\gamma_{A}A+\gamma_{GA}GA+f(\widetilde{Y}_{1})+\bm{\gamma}_{X}^{\top}\bm{X}.
\end{equation*}
At genotype $g$, the treatment contrast is $\gamma_{A}+\gamma_{GA}g$, holding baseline BMI and other covariates fixed. The coefficient $\gamma_{GA}$ gives the change in that contrast per additional allele in BMI units. If $\gamma_{A}\neq 0$ and $\gamma_{GA}=0$, the treatment contrast is $\gamma_{A}$ for every genotype. A variant with $\gamma_{G}\neq 0$ is then prognostic alone, with the same per-allele association with follow-up BMI under both strategies. If $\gamma_{GA}\neq 0$, the treatment effect varies by genotype on the BMI scale. For example, treatment may improve outcomes for one genotype and have little effect or cause harm for another. The interaction estimate and its confidence interval quantify this variation and its uncertainty. Including a genotype-by-baseline interaction, as in the preceding section, allows the per-allele association to vary with baseline BMI, while a treatment-by-baseline interaction allows the treatment effect to vary with baseline BMI.

When the analysis includes only treated patients ($A=1$), the genotype and interaction terms collapse to $(\gamma_{G}+\gamma_{GA})G$. The treated-only coefficient $\alpha_{G}$ from the preceding section corresponds to this sum, leaving the predictive and prognostic components unresolved. Su et al.'s primary BMI-change GWAS and German et al.'s analysis of weight loss among GLP1 receptor agonist users used this design.\cite{su2026,german2025} A reference group ($A=0$) is needed to estimate its per-allele association $\gamma_{G}$. The difference between the groups' per-allele associations gives $\gamma_{GA}$.

To compare strategies on the relative-change scale, we denote the joint model's fitted mean follow-up BMI under $A=t$ by $m_{t}(g,y_{1},\bm{x})$. Applying the preceding section's averaging formula at genotypes $g$ and $g+1$ gives $R_{1}(g)$ and $R_{1}(g+1)$ under treatment and $R_{0}(g)$ and $R_{0}(g+1)$ under the reference strategy. All four means are standardized to the same target population of treated participants. The treatment contrasts are $R_{1}(g)-R_{0}(g)$ and $R_{1}(g+1)-R_{0}(g+1)$, respectively. In the absence of treatment effect modification, these contrasts are equal in expectation. Let $\mathbb{E}_{\star}$ denote expectation over the target population's joint distribution of baseline BMI and other covariates. For the model above, the expected additive treatment effect modification per allele relative to baseline BMI is
\begin{equation*}
\mathbb{E}_{\star}\!\left[\frac{\gamma_{GA}}{Y_{1}}\right]=\bigl[R_{1}(g+1)-R_{0}(g+1)\bigr]-\bigl[R_{1}(g)-R_{0}(g)\bigr].
\end{equation*}
Standardizing to a common distribution of baseline BMI and covariates prevents differences in those distributions across genotype groups from contributing to the contrast. When the study design identifies causal treatment effects, this contrast quantifies how much the effect of treatment versus the reference strategy differs per additional allele, relative to patients' starting BMI.

Randomized comparisons support estimation of treatment effects within genotype groups. In observational studies, we recommend defining a common eligible population, aligning the start and duration of follow-up across strategies, ensuring adequate overlap, and adjusting for pretreatment common causes of treatment and outcome. Matching on relevant pretreatment characteristics can help construct a comparison cohort for the joint model. In either design, requiring a follow-up BMI measurement can bias the interaction estimate if, for example, patients with little weight loss are less likely to have BMI recorded under one strategy. We recommend reporting follow-up availability by strategy and genotype, measurement timing, and known reasons for missing BMI.

\section*{\normalsize Conclusion}

We have highlighted three emerging issues in pharmacogenetic studies of treatment response. A constant per-allele association in a baseline-adjusted relative-change model forces the corresponding follow-up contrast to be proportional to baseline. Conditioning on a heritable baseline can induce collider bias. Restricting analysis to treated patients with recorded follow-up can introduce selection bias, and treated-only analyses cannot distinguish prognosis from treatment effect modification.

We recommend replacing regressions of relative change adjusted for baseline with direct models of follow-up. When relative change is of interest, predicted individual relative changes can be calculated from the fitted model and averaged over a common target population. We also recommend reporting genetic associations with baseline, comparing follow-up estimates with and without baseline adjustment, and documenting eligibility, treatment initiation, and follow-up availability. Claims that a variant is predictive require a credible comparison with a specified reference strategy. A joint follow-up model with a genotype-by-treatment interaction can assess whether the treatment effect varies by genotype.

\section*{\normalsize Funding}
D.J.F. is supported by a NIHR academic clinical lectureship. A.P.K. is supported by a UK Research and Innovation Future Leaders Fellowship (MR/T040912/1), a Moorfields Eye Charity Career Development Fellowship, and a Lister Institute of Preventive Medicine Fellowship.

\section*{\normalsize Author contributions}
A.P.K. and Z.R.M. conceived the study. Z.R.M. developed the mathematical argument and drafted the manuscript. All authors contributed to technical review, interpretation, and revision of the original manuscript.

\section*{\normalsize Conflicts of interest}
\begingroup
\setlength{\emergencystretch}{2em}
D.J.F. reports consulting and/or research support from Abbvie, Astellas, Apellis, Boehringer Ingelheim, Galimedix, Google Health, Macuject, NIHR, Regenerative Patch Technologies, Roche, and Tavo Biotherapeutics. A.P.K. is a consultant to AbbVie, Aerie, Allergan, Glaucore, Google Health, Heidelberg, Novartis, Regeneron, Reichert, Santen, Seonix Bio, Th\'ea, and Topcon. T.W.S. is currently an employee of Alnylam, was formerly an employee of Insitro, and has consulted for Curie Bio within the past 12 months. C.O. is an employee and shareholder at Eli Lilly. Z.R.M., H.A. and G.D.S. declare no competing interests.
\par
\endgroup

\section*{\normalsize Acknowledgments}
GPT-6.2 Sol was used to assist with proofreading and formatting this manuscript. The authors have reviewed and take responsibility for the content. 

\begingroup
\urlstyle{same}
\raggedright

\endgroup

\clearpage

\end{document}